\documentclass[%
 reprint,
 amsmath,amssymb,
 aps,prd,
 superscriptaddress,
 nofootinbib,
 floatfix,
]{revtex4-2}

\usepackage{graphicx}
\usepackage{booktabs}
\usepackage{makecell}
\usepackage{orcidlink}
\usepackage{hyperref}
\hypersetup{colorlinks=true,linkcolor=blue,citecolor=blue,urlcolor=blue}

\newcommand{\Gdcdm}{\Gamma_{\mathrm{dcdm}}}
\newcommand{\Geff}{\Gamma_{\mathrm{eff}}}
\newcommand{\fdcdm}{f_{\mathrm{dcdm}}}
\newcommand{\taudcdm}{\tau_{\mathrm{dcdm}}}
\newcommand{\taueff}{\tau_{\mathrm{eff}}}
\newcommand{\omini}{\omega^{\mathrm{ini}}_{\mathrm{dcdm}}}
\newcommand{\omcdm}{\omega_{\mathrm{cdm}}}
\newcommand{\kmsMpc}{\mathrm{km}~\mathrm{s}^{-1}~\mathrm{Mpc}^{-1}}
\newcommand{\mnusum}{\textstyle\sum m_\nu}

\begin{document}

\title{Constraints and forecasts on the lifetime and fraction of decaying
dark matter from Planck, DESI, Pantheon+ and future redshift-space
distortions}

\author{Javier Ju\'arez-Jim\'enez\,\orcidlink{0009-0004-8314-7776}}
\email{jj225570742@alm.buap.mx}
\affiliation{Facultad de Ciencias F\'{\i}sico Matem\'aticas, Benem\'erita
 Universidad Aut\'onoma de Puebla, Apdo.\ Postal 1152, Puebla, Pue., M\'exico}

\author{Ana Avilez-L\'opez\,\orcidlink{0000-0003-2223-4716}}
\email{ana.avilezlopez@correo.buap.mx}
\affiliation{Facultad de Ciencias F\'{\i}sico Matem\'aticas, Benem\'erita
 Universidad Aut\'onoma de Puebla, Apdo.\ Postal 1152, Puebla, Pue., M\'exico}
\affiliation{Centro Internacional de F\'{\i}sica Fundamental, Benem\'erita
 Universidad Aut\'onoma de Puebla, Apdo.\ Postal 1152, Puebla, Pue., M\'exico}

\date{\today}

\begin{abstract}
We present updated cosmological constraints on a decaying cold dark matter (DCDM)
model, in which a fraction of the cold dark matter decays into dark radiation, and
forecast the sensitivity of future redshift-space distortion (RSD) surveys. We
combine cosmic microwave background data from Planck PR3, baryon acoustic
oscillations from DESI DR2 and Type Ia supernovae from Pantheon+, leaving the sum of
the active neutrino masses as a free parameter. We find that the decay rate $\Gdcdm$
and the unstable fraction $\fdcdm$ are not individually constrained by these data: a
large decay rate remains viable when the unstable fraction is small, and what the
data bound is their product, the effective decay rate of the total cold dark matter
$\Geff\equiv\fdcdm\,\Gdcdm$. We obtain $\Geff < 3.05~\kmsMpc$ (95\% C.L.),
equivalently $\taueff > 321$~Gyr, tightening the previous best limit on this
combination by $19\%$. The total initial cold dark matter density is constrained at
the sub-percent level, $\omcdm+\omini = 0.1183\pm0.0007$, and we obtain
$\mnusum < 0.075$~eV (95\% C.L.) within the extended model. We then employ a
Fisher-matrix formalism with mock $f\sigma_8$ measurements from Euclid and BOSS, and
find that the forecast uncertainty on $\Geff$ is independent of the unstable
fraction, $\sigma(\Geff)=4.24~\kmsMpc$. This is complementary to existing
weak-lensing forecasts, which constrain the unstable fraction rather than the decay
rate, and highlights the role of RSD probes in testing dark matter stability.
\end{abstract}


\maketitle

\section{Introduction}
Dark Matter (DM) is essential in the structure formation process, although no dark matter particle has been directly detected so far, there are several observational evidences of its existence due to the effects of its gravitational influence. Therefore, its nature at fundamental level is unknown until today, leading to the famous \textit{Dark Matter Problem}. Among the favorite candidates, one of the most widely studied are the so-called Weakly Interacting Massive Particles (WIMPs) which typically arise within supersymmetric extensions of the standard model of fundamental particles as the lightest supersymmetric partners of the standard ones. In the standard cosmological scenario, dark matter particles were coupled to the cosmic plasma via a weak interaction in the early universe, and later they decoupled from it through a non-equilibrium process giving rise to the dark matter relic responsible of shaping the distribution of matter that we observe in the late universe \cite{Planck:2018vyg}. This dark matter relic is typically assumed to behave as a non-collisional perfect fluid dubbed cold dark matter (CDM) and at the fundamental level is assumed to be made of electrically and color-neutral stable particles. Although the assumption of the stability of dark matter is reasonable given its non-detection so far at Earth scales, at cosmic scales this assumption might be relaxed \cite{hambye2010stabilityparticledarkmatter}. Dark matter might be unstable as long as its lifetime is comparable to the age of the universe without spoiling the non-direct-detection constraints. This motivates the consideration of decaying cold dark matter (DCDM) scenarios, in which all or part of the DM content might be unstable. Interestingly, even though the decay rate of dark matter has been strongly constrained in a host of works so that its decaying products remain undetected in earth laboratories, a slow decay of dark matter would alter the fluid properties of dark matter and its gravitational influence on other species. Consequently, the process of structure formation would be altered if a fraction of dark matter is slightly unstable. In recent works bounds on the lifetime of dark matter have been derived from cosmological data \cite{Ichiki_2004,Lattanzi_2007,Amigo_2009,Lattanzi:2013uza,Audren:2014bca, Aoyama:2014tga,Poulin_2016,Alvi:2022aam}. Also the thermodynamics of the decaying process has been studied in \cite{Juarez-Jimenez:2025}. An interesting result of the previous work is that the fluid properties of dark matter and its decaying products differ from those species in equilibrium.

In this work we aim to determine a forecast for the uncertainties of the lifetime and fraction of DCDM by using the potential of redshift-space distortions (RSD) as a probe of these models. We focus on two parameters that characterize the $\Lambda$DCDM framework: the decay rate $\Gdcdm$ (or its lifetime $\Gamma^{-1}_{\mathrm{dcdm}} \equiv \taudcdm$) and the fraction $\fdcdm$ of the initial cold dark matter density that is unstable, defined in Eq.~\eqref{eq:f}. Implementing a Markov Chain Monte Carlo (MCMC) analysis with CLASS \cite{lesgourgues2011cosmiclinearanisotropysolving, Blas:2011rf} and Cobaya \cite{Torrado:2020dgo} we obtained fiducial parameters, and with them, we employed the Fisher matrix formalism \cite{hobson_jaffe_liddle_mukerjee_parkinson_2014, e18060236} to forecast parameters uncertainties. Mock measurements of $f\sigma_8(z)$, which characterize the growth rate of cosmic structures, particularly developed from the Euclid  and BOSS collaboration \cite{Euclid:2021xmh, Hamaus:2020cbu}, are used as observational inputs. By comparing the fiducial DCDM model with this observational data, we can quantify how RSD can contribute to constrain dark matter lifetime and complement existing limits from early and late Universe probes.

When only a fraction of the dark matter is unstable, the decay rate and that fraction are not separately measurable from linear cosmological data, because the observables respond essentially to their product. This was already recognised by Poulin et al. \cite{Poulin_2016}, who for lifetimes longer than the age of the Universe cast their constraint in the form $\fdcdm\Gdcdm<5.9\times10^{-3}~\mathrm{Gyr}^{-1}$. We adopt the same combination here, writing it as $\Geff\equiv\fdcdm\Gdcdm$, and update the bound with DESI DR2 BAO measurements; both our MCMC posteriors and the Fisher forecast recover this structure independently.

A preliminary version of the Fisher forecast presented below, computed at a fiducial cosmology that did not include DESI DR2 and without the accompanying MCMC analysis, appeared in Ref.~\cite{JuarezJimenez:2025forecast}. The present work supersedes it: the fiducial model is now taken from the MCMC analysis of Section~\ref{sec:mcmc}, and the forecast bounds change accordingly.

The constraints discussed above come almost entirely from the cosmic microwave
background and from geometric probes of the expansion history, both of which respond
to the time-integrated effect of the decay rather than to its instantaneous rate. The
growth of structure carries complementary information, since a decaying component
modifies the rate at which perturbations grow at each redshift, a signature imprinted
directly on the redshift-space clustering of galaxies through $f\sigma_8(z)$. These
measurements are about to improve substantially: the DESI collaboration forecasts an
aggregate sub-percent precision on $f\sigma_8$ over its full redshift range
\cite{DESI:2016fyo, DESI:2023dwi}, and Euclid will extend them to $z\simeq2$. This
motivates a forecast, since knowing in advance which combination of the decay
parameters growth data can constrain, where in redshift that information comes from,
and how it compares with what geometric probes already deliver, determines which of
the degeneracies that limit present constraints these surveys can realistically break.

Forecasts of this kind exist for other observables. Hubert et
al.~\cite{Hubert:2021khy} combined $N$-body simulations with a Fisher analysis of a
Euclid-like weak-lensing survey, obtaining $\taudcdm>75$~Gyr from lensing alone in the
fully unstable case, $182$~Gyr with Planck priors and $275$~Gyr if baryonic feedback is
independently calibrated, together with bounds on the unstable fraction itself,
$\fdcdm<0.49$, $0.21$ and $0.13$, for a rapidly decaying subcomponent. The DESI
collaboration has forecast the precision of its own growth-rate measurements
\cite{DESI:2016fyo, DESI:2023dwi}, though without analysing decaying dark matter. To
our knowledge no forecast of the sensitivity of redshift-space distortions to this
model has been presented. Our contribution is therefore twofold: we update the bound on
the effective decay rate with DESI DR2 BAO measurements, which have not previously been
applied to this model, while treating $\mnusum$ as a free parameter rather than fixing
it; and we quantify what redshift-space distortions can add, finding an answer
complementary to Ref.~\cite{Hubert:2021khy} in a specific sense, namely that weak
lensing constrains the unstable fraction whereas growth-rate measurements constrain the
decay rate of the total cold dark matter while leaving the fraction essentially free.
Neither probe determines both parameters on its own.

The structure of this paper is as follows: In Section 2, we introduce the theoretical framework that describes the $\Lambda$DCDM model and summarize the relevant modifications to the background by introducing linear perturbations. Section 3 describes the MCMC analysis and presents the updated constraints. Section 4 introduces redshift-space distortions in the $\Lambda$DCDM framework. Section 5 presents the Fisher Matrix formalism used to forecast parameter uncertainties. We discuss our results in Section 6. Finally, in Section 7 we conclude and describe briefly the implications for future cosmological observations.

\section{\texorpdfstring{$\Lambda$DCDM}{Lambda-DCDM}  cosmological model}

In this paper, we investigate the simplest scenario of a decaying cold dark matter (DCDM) model, where a cold dark matter \textit{mother} particle decays into a massless \textit{daughter} particle known as dark radiation (DR). This daughter particle belongs to the dark sector, making it a relativistic component that does not interact with the Standard Model particles.

Because dark matter must remain stable on cosmological timescales to fulfill its role in large-scale structure formation and satisfy indirect detection constraints, we focus specifically on particles with lifetimes comparable to the age of the Universe. This approach is further supported by particle physics principles: most Standard Model particles are unstable with lifetimes spanning many orders of magnitude, whereas absolute stability requires imposition of exact symmetries. Since observations do not exclude the possibility of dark matter being unstable yet cosmologically long-lived, this scenario presents a more natural framework than involving unknown symmetry mechanisms.

\subsection{Background evolution}

It can be shown that, after considering an exponential decay of the comoving number of DCDM particles and applying the First Law of Thermodynamics \cite{kolb_turner_1994}, the background densities of DCDM and of the dark radiation obey the following coupled equations \cite{Audren:2014bca}:

\begin{equation}
    \dot{\rho}_{\mathrm{dcdm}}+3 \left(\frac{\dot{a}}{a} \right)\rho_{\mathrm{dcdm}}=-\Gdcdm\rho_{\mathrm{dcdm}},
    \label{density_1}
\end{equation}
\begin{equation}
    \dot{\rho}_{\mathrm{dr}}+4 \left(\frac{\dot{a}}{a} \right)\rho_{\mathrm{dr}}=\Gdcdm\rho_{\mathrm{dcdm}},
    \label{density_2}
\end{equation}

where dots denote derivatives with respect to proper time, $H=\dot a/a$ is the Hubble rate, and $\Gdcdm$ is the decay rate. In the absence of decay ($\Gdcdm\to 0$) the two densities scale as $\rho_{\mathrm{dcdm}}\propto a^{-3}$ and $\rho_{\mathrm{dr}}\propto a^{-4}$, as expected for a non-relativistic and a relativistic species respectively, and the DCDM component becomes indistinguishable from ordinary stable cold dark matter. The source term on the right-hand side transfers energy from the parent to the radiation, conserving the total energy.

Because for the decay rates allowed by current data the decay is only significant at late times, it is convenient to characterise the abundance of the unstable species through its \emph{rescaled initial density} \cite{Audren:2014bca},
\begin{equation}
\omini \equiv \frac{\rho^{\mathrm{ini}}_{\mathrm{dcdm}}\,a^3_{\mathrm{ini}}}{\rho_{\mathrm{crit},0}}\,h^2 ,
\label{eq:omegaini}
\end{equation}
that is, the density the decaying species would have today had it not decayed. 
Two derived quantities are of particular physical interest. The first is the fraction of the total initial cold dark matter that is unstable,
\begin{equation}
 \fdcdm \equiv\frac{\omini}{\omcdm+\omini},
\label{eq:f}
\end{equation}
which satisfies $0\le \fdcdm\le 1$ by construction, with $\fdcdm\to 0$ recovering $\Lambda$CDM and $\fdcdm = 1$ corresponding to a fully unstable dark sector. The second is the DM lifetime $\taudcdm = 1/\Gdcdm$, which we express in Gyr using the conversion
$1~\kmsMpc = 1.022\times 10^{-3}~\mathrm{Gyr}^{-1}$, that is
$1~\mathrm{Gyr}^{-1} = 977.8~\kmsMpc$. 

As will become clear in Sections~\ref{sec:mcmc} and \ref{sec:fisher}, neither $\Gdcdm$ nor $\fdcdm$ is separately measurable from the growth of structure: the observable response depends on their product. It is therefore useful to define the \emph{effective decay rate of the total cold dark matter},
\begin{equation}
\Geff \equiv \fdcdm\,\Gdcdm ,
\label{eq:Geff}
\end{equation}
which quantifies the rate at which the \emph{whole} cold dark matter component loses mass to dark radiation, and reduces to $\Gdcdm$ in the fully unstable limit $\fdcdm=1$. We likewise define $\taueff \equiv 1/\Geff$.

\subsection{Perturbations}

At the perturbative level, the decay of DM introduces an energy and momentum exchange between both dark species \cite{Audren:2014bca}:

\begin{equation}
    \nabla_{\mu}T^{\mu}_{\mathrm{dcdm}} = -a\Gdcdm\rho_{\mathrm{dcdm}}(1+\delta_{\mathrm{dcdm}}),
\end{equation}

\begin{equation}
    \nabla_{\mu}T^{\mu}_{\mathrm{dr}} = a\Gdcdm\rho_{\mathrm{dcdm}}(1+\delta_{\mathrm{dcdm}}).
\end{equation}

Given that the total energy-momentum remains conserved, the density contrasts $\delta_i$ and velocity divergences $\theta_i$ evolve, in the conformal Newtonian gauge with the metric convention
\begin{equation}
ds^2 = a^2(\tau)\left[-(1+2\psi)\,d\tau^2 + (1-2\phi)\,\delta_{ij}dx^i dx^j\right] ,
\end{equation}
in the form given in Ref.~\cite{Audren:2014bca}:

\begin{equation}
    \delta_{\mathrm{dcdm}}'= -\theta_{\mathrm{dcdm}}+3\phi' - a\Gdcdm\psi,
\end{equation}

\begin{equation}
    \theta_{\mathrm{dcdm}}' = -\frac{a'}{a}\theta_{\mathrm{dcdm}}+ k^2\psi,
\end{equation}

\begin{equation}
    \delta_{\mathrm{dr}}'= -\frac{4}{3}(\theta_{\mathrm{dcdm}}-3\phi')+a\Gdcdm\frac{\rho_{\mathrm{dcdm}}}{\rho_{\mathrm{dr}}}(\delta_{\mathrm{dcdm}}-\delta_{\mathrm{dr}}+\psi),
\end{equation}

\begin{equation}
\begin{split}
    \theta_{\mathrm{dr}}'={}&\frac{k^2}{4}\delta_{\mathrm{dr}}-k^2\sigma_{\mathrm{dr}}+k^2\psi \\
    &-a\Gdcdm \frac{3\rho_{\mathrm{dcdm}}}{4\rho_{\mathrm{dr}}}\bigg (\frac{4}{3}\theta_{\mathrm{dr}}-\theta_{\mathrm{dcdm}}\bigg),
\end{split}
\end{equation}

where $\psi$ and $\phi$ are the metric potentials, primes denote derivatives with respect to conformal time $\tau$, $k$ is the wavenumber, and $\sigma_{\mathrm{dr}}$ is the dark-radiation shear. These are Eqs.~(2.10)--(2.13) of Ref.~\cite{Audren:2014bca} specialised to this gauge, for which the metric source terms of that reference take the values $\mathfrak{m}_{\rm cont}=-3\phi'$ and $\mathfrak{m}_\psi=\psi$.

The decay of dark matter, as seen above, modifies the density and velocity perturbations, leading to a change in the growth of cosmic structures \cite{FrancoAbellan:2021sxk, Enqvist_2015}. In particular, the decay rate $\Gdcdm$ or the fraction of unstable DM, $\fdcdm$ can alter the growth factor $D(z)$ and the growth rate $f(z)=d\ln D/d \ln a$, as well as the combined observable $f\sigma_8$. These effects directly impact redshift-space distortions, making RSD measurements a sensitive probe to constrain the parameters of the $\Lambda$DCDM model, as will be seen in Section~\ref{sec:fisher}.

All background and perturbation equations are solved with the Boltzmann code
\textsc{class} \cite{lesgourgues2011cosmiclinearanisotropysolving, Blas:2011rf}.

\section{Constraints of \texorpdfstring{$\Lambda$DCDM}{Lambda-DCDM} parameters from Planck, DESI and Pantheon+}
\label{sec:mcmc}

\subsection{Methodology}

We perform Bayesian parameter inference with the Metropolis--Hastings sampler implemented in \textsc{Cobaya} \cite{Torrado:2020dgo}, interfaced with \textsc{class}. We sample the standard $\Lambda$CDM parameters $(\omega_b, A_s, n_s, \tau_{\rm reio}, H_0)$ together with the DCDM sector and, in our baseline analysis, the sum of the active neutrino masses. For the dark matter sector we do \emph{not} sample the two densities $\omcdm$ and $\omini$ directly. These are almost perfectly anticorrelated, because the CMB fixes their sum but not their individual values, and sampling them separately produces a badly conditioned chain. Instead we sample the total initial density and the unstable fraction,
and reconstruct the individual densities as derived parameters. Neutrinos are modelled as three degenerate massive species, with $\mnusum$ sampled with a flat prior in $[0,1]$~eV. All priors are flat; the decay rate is sampled in $\Gdcdm\in[0,30]~\kmsMpc$. The Planck nuisance parameters are varied and marginalised over.

We ran four independent chains per data combination and monitored convergence with the Gelman--Rubin statistic $\hat R$ \cite{Gelman:1992zz}, requiring $\hat R-1<0.01$. We discard the first 30\% of each chain as burn-in. We analyse the two data combinations listed in Table~\ref{tab:datasets}. The first is our baseline; the second removes the CMB in order to test how much of the constraint is driven by early-universe information.

\begin{table*}[tb]
\centering
\caption{Data combinations analysed in this work.}
\label{tab:datasets}
\footnotesize
\begin{tabular}{ll}
\toprule
Label & Likelihoods \\
\midrule
Planck+DESI+Pantheon+ & Planck PR3 (TTTEEE + lowE + lensing) \cite{Planck:2019nip} \\
 & \quad + DESI DR2 BAO \cite{DESI:2025zgx} + Pantheon+ \cite{Scolnic:2021amr, Brout:2022vxf} \\
DESI+Pantheon+ (no CMB) & DESI DR2 BAO + Pantheon+ + BBN prior on $\omega_b$ \\
\bottomrule
\end{tabular}
\end{table*}

\subsection{Results}

\begin{figure*}[tb]
\centering
\includegraphics[width=0.82\textwidth]{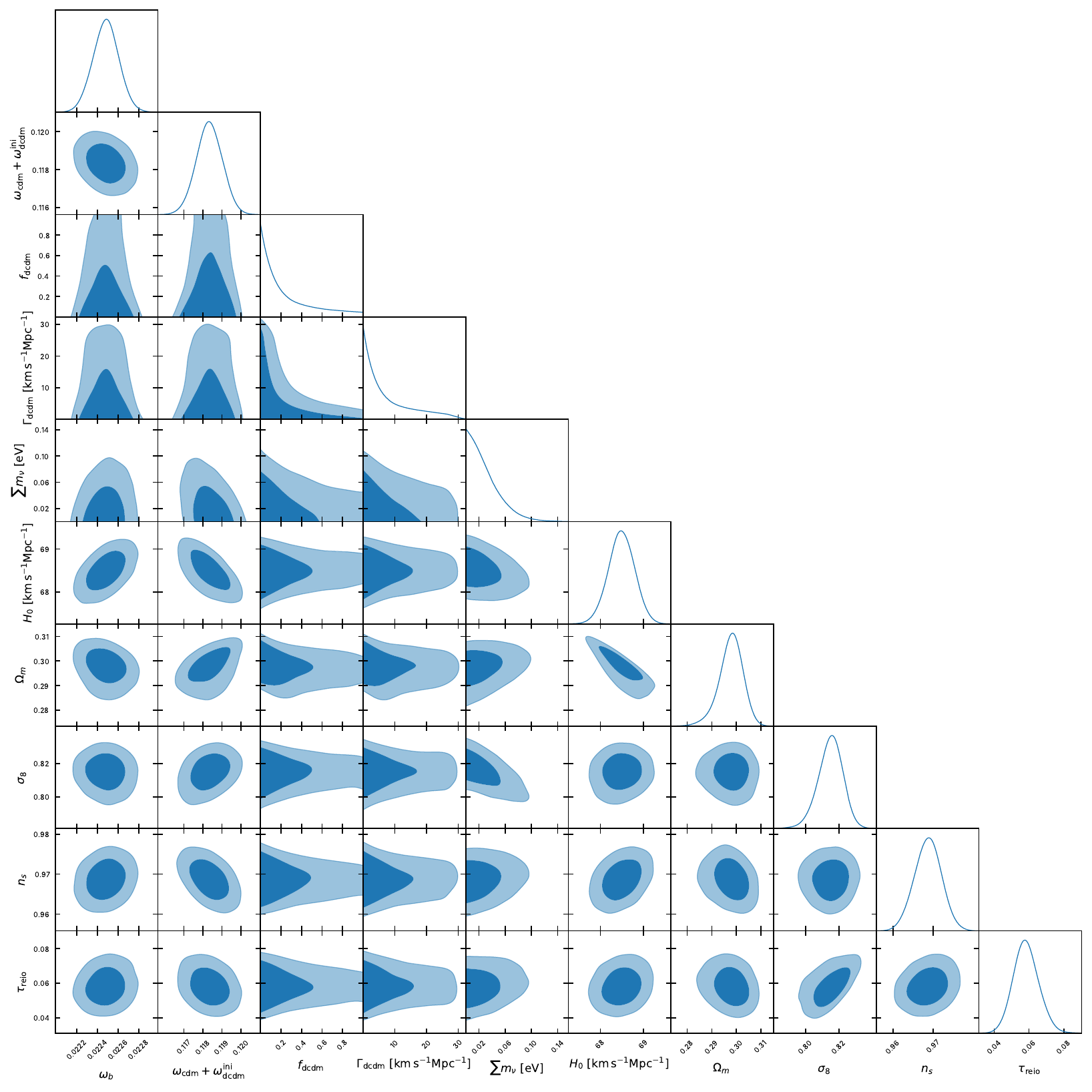}
\caption{Marginalised 68\% and 95\% confidence contours for the DCDM model from the baseline combination Planck PR3 + DESI DR2 + Pantheon+, with $\mnusum$ free. The well-constrained parameters show clean Gaussian posteriors, whereas $\fdcdm$, $\Gdcdm$ and $\mnusum$ decay monotonically from the lower prior edge.}
\label{fig:triangle}
\end{figure*}

\begin{figure*}[tb]
\centering
\includegraphics[width=0.78\textwidth]{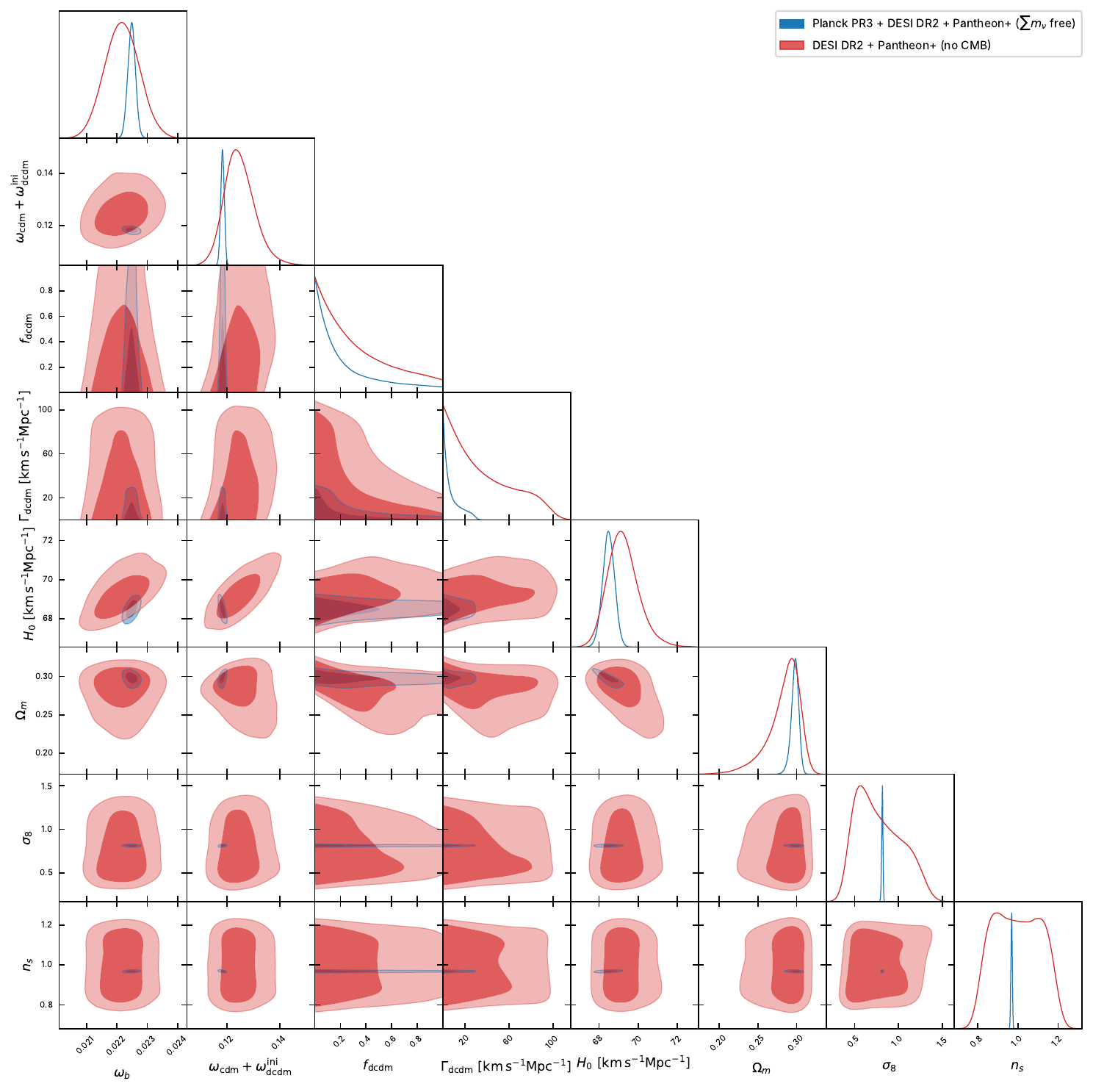}
\caption{Comparison of the two data combinations over the parameters they share: Planck+DESI DR2+Pantheon+ in blue, DESI DR2+Pantheon+ without the CMB in red. Removing the CMB leaves the primordial sector essentially unconstrained.}
\label{fig:triangle_comp}
\end{figure*}

Table~\ref{tab:constraints_main} summarises the marginalised constraints and Table~\ref{tab:bounds_dcdm} gives the bounds on the DCDM sector. Figure~\ref{fig:triangle} shows the posteriors for the baseline combination and Figure~\ref{fig:triangle_comp} compares the two data sets.

\begin{table*}[tb]
\centering
\caption{Marginalised constraints (mean $\pm 1\sigma$) on the cosmological parameters of the DCDM model. For the cold dark matter sector we report the well-constrained combination $\omcdm+\omini$ rather than the individual densities, which are strongly anticorrelated. Parameters bounded against the prior edge are reported in Table~\ref{tab:bounds_dcdm}.}
\label{tab:constraints_main}
\footnotesize
\begin{tabular}{lcc}
\toprule
Parameter & \makecell{Planck+DESI DR2\\+Pantheon+} & \makecell{DESI DR2+Pantheon+\\(no CMB)} \\
\midrule
$10^{2}\,\omega_b$   & $2.2482\pm0.0127$ & $2.2167\pm0.0563$ \\[2pt]
$\omcdm+\omini$      & $0.1183\pm0.0007$ & $0.1249\pm0.0059$ \\[2pt]
$\ln(10^{10}A_s)$    & $3.0494\pm0.0146$ & $2.747\pm0.662$ \\[2pt]
$n_s$                & $0.9687\pm0.0034$ & $0.998\pm0.116$ \\[2pt]
$\tau_{\rm reio}$    & $0.0583\pm0.0073$ & --- \\[2pt]
\midrule
$H_0~[\kmsMpc]$      & $68.49\pm0.30$    & $69.24\pm0.80$ \\[2pt]
$\Omega_m$           & $0.2977\pm0.0050$ & $0.2838\pm0.0213$ \\[2pt]
$\sigma_8$           & $0.8148\pm0.0075$ & $0.774\pm0.258$ \\
\bottomrule
\end{tabular}
\end{table*}

\begin{table*}[tb]
\centering
\caption{Upper limits (95\% C.L.) on the DCDM sector. Entries marked with $\dagger$ are limits on $\Gdcdm$ obtained with $\fdcdm$ free. }
\label{tab:bounds_dcdm}
\footnotesize
\begin{tabular}{lcc}
\toprule
Parameter & \makecell{Planck+DESI DR2\\+Pantheon+} & \makecell{DESI DR2+Pantheon+\\(no CMB)} \\
\midrule
$\fdcdm$                              & $<0.82$  & $<0.86$ \\[2pt]
$\omini$                              & $<0.097$ & $<0.109$ \\[2pt]
$\mnusum~[\mathrm{eV}]$               & $<0.075$ & --- \\[2pt]
\midrule
$\Geff=\fdcdm\Gdcdm~[\kmsMpc]$        & $\mathbf{<3.05}$ & $<26.7$ \\[2pt]
$\taueff=1/\Geff~[\mathrm{Gyr}]$      & $\mathbf{>321}$  & $>36.7$ \\[2pt]
\midrule
$\Gdcdm~[\kmsMpc]$                    & $<24.9^{\dagger}$ & $<90.4^{\dagger}$ \\[2pt]
$\taudcdm~[\mathrm{Gyr}]$             & $>39^{\dagger}$   & $>11^{\dagger}$ \\
\bottomrule
\end{tabular}
\end{table*}

The Hubble constant obtained from the baseline combination is $H_0 = 68.49\pm0.30~\kmsMpc$, in agreement with the $\Lambda$CDM Planck value. The total initial cold dark matter density is determined at the sub-percent level,
\begin{equation}
\omcdm+\omini = 0.1183\pm0.0007 ,
\end{equation}
consistent with the $\Lambda$CDM Planck value. We emphasise that this is a far stronger statement than it may appear: quoting separate one-sided limits on $\omcdm$ and $\omini$ would report the same information (the total density) twice, while suggesting to the reader that both components may be small simultaneously, which the data exclude.

Within the extended model we also obtain a constraint on the neutrino sector, $\mnusum<0.075$~eV at 95\% C.L. This is only mildly weaker than the $\Lambda$CDM bound from DESI DR2 combined with the CMB \cite{DESI:2025zgx}, indicating that the extra freedom of the decaying sector does not appreciably degrade the neutrino mass measurement.

\begin{figure}[tb]
\centering
\includegraphics[width=\columnwidth]{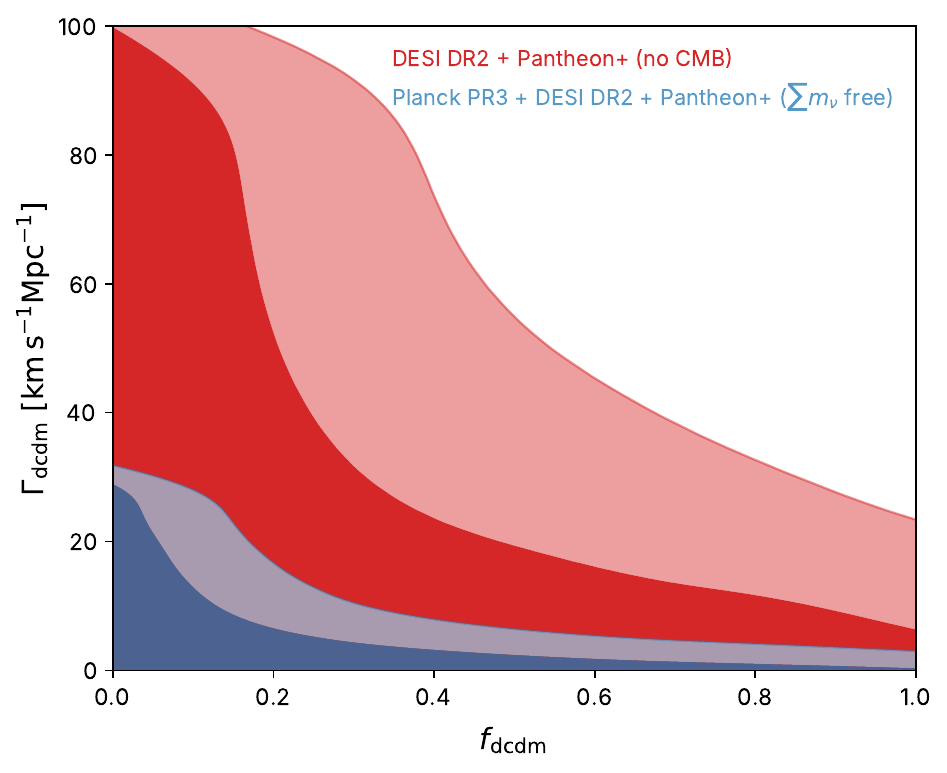}
\caption{Posterior samples in the $\Gdcdm$--$\fdcdm$ plane for the two data combinations. The allowed region is hyperbolic: large decay rates survive only when the unstable fraction is small.}
\label{fig:degeneracy}
\end{figure}

We found a strong degeneracy between $\Gdcdm$ and $\fdcdm$, displayed in Figure~\ref{fig:degeneracy}. A large decay rate is compatible with the data provided that the unstable fraction is correspondingly small. In the limit $\fdcdm\to0$ the model reduces to $\Lambda$CDM exactly, for any value of $\Gdcdm$, so that an entire corner of parameter space fits the data equally well and cannot be excluded by any amount of additional data of this kind.

The combination that \emph{is} bounded is the effective decay rate $\Geff=\fdcdm\Gdcdm$ defined in Eq.~\eqref{eq:Geff}. We therefore quote
\begin{equation}
\begin{gathered}
\Geff < 3.05~\kmsMpc \quad (95\%~\mathrm{C.L.}), \\
\mathrm{equivalently}\qquad \taueff > 321~\mathrm{Gyr},
\end{gathered}
\label{eq:main_bound}
\end{equation}
for the baseline combination, as the main result of the MCMC analysis. This is directly comparable with the bound obtained by Poulin et al. \cite{Poulin_2016} on the same combination, $\fdcdm\Gdcdm<5.9\times10^{-3}~\mathrm{Gyr}^{-1}$, that is $\Geff<5.8~\kmsMpc$ or $\taueff>170$~Gyr, derived from Planck 2015 together with the BAO and supernova data available at the time. The tightest previous limit on the same combination is that of Nygaard et al. \cite{Nygaard:2020sow}, $\fdcdm\Gdcdm<3.72\times10^{-3}~\mathrm{Gyr}^{-1}$ from Planck 2018 and BOSS DR12, equivalent to $\taueff>269$~Gyr; our result improves on it by $19\%$, as discussed in Section~\ref{sec:comparison}. In the fully unstable limit $\fdcdm=1$ one has $\Geff=\Gdcdm$, so the bound may also be placed alongside the classic lifetime limit of Audren et al. \cite{Audren:2014bca}, $\taudcdm>160$~Gyr.


\section{Redshift Space Distortions within the \texorpdfstring{$\Lambda$DCDM}{Lambda-DCDM} Model}

In the next years (and decades) large amounts of data of the distribution of matter
at large scales are to be extracted. These large datasets of information promise to improve our knowledge about the properties of dark matter as a macroscopic system.
Surveys such as BOSS and DESI already measure redshift-space distortions (RSD) and forthcoming ones such as Euclid will do so with substantially higher precision. RSD thus
provide a direct probe of the growth rate and, consequently, of the DCDM
parameters.

In an inhomogeneous universe, matter density fluctuations generate gravitational fields, which in turn produce accelerations that act back on the matter itself, creating a peculiar velocity field $\vec{v}_p$ which are deviations from the homogeneous expansion described by Hubble’s law. The total redshift $z_{tot}$ of an object is then the sum of the background cosmological redshift $\bar{z}$ and a small perturbation $\delta z$ due to local inhomogeneities. This leads to a generalized Hubble relation of the form:

\begin{equation}
    c\,z_{tot} = Hr+ \vec{v}_p \cdot \hat{n}. \label{redshift_total}
\end{equation}

In the last equation $\hat{n}$ denotes the unit vector pointing towards the line of sight, which is the only direction contributing to redshift measurements. This allows to derive an expression for the position of an object in real-space position as: $\vec{r}=r\hat{n}$. We now define a redshift-space coordinate  $s$ in analogy to the real-space distance $r$, such that the position vector in redshift-space becomes $\vec{s} = s\hat{n}$. The total redshift $z_{tot}$ can now be expressed through an effective Hubble law that incorporates both the background Hubble flow and peculiar velocity contributions:

\begin{equation}
    c\,z_{tot} = H(t) s,
\end{equation}

therefore, we can find a relation between $s$ and $r$:

\begin{equation}
    s = r + \frac{\vec{v}_p \cdot \hat{n}}{H},
\end{equation}

Here, $s$ denotes the observable redshift-space distance (distinct from real-space distance $r$).

Therefore, the difference between the position of an object in redshift and  real spaces is proportional to peculiar velocities. Therefore, RSD are observational signatures of these perturbations and these measurements provide direct measurements of the growth function.

\subsection{Kaiser Effect}

A key RSD is the Kaiser effect, quantified by the void-galaxy correlation function $\xi(r)$. In redshift-space, this takes the form \cite{Hamaus:2017dwj}:

\begin{equation}
    \xi^s(s) = \xi(r)+\frac{f/b}{3}\bar{\xi}(r)+\frac{f}{b}\mu^2 [\xi(r)-\bar{\xi}(r)],
\end{equation}

where $\xi(r)$ is the correlation function in the configuration space, i.e. it quantifies the extent of clustering of matter at a comoving distance $r$:

\begin{equation}
\begin{split}
    \xi(r) &\equiv \langle \delta(\vec{x})\delta(\vec{x}+\vec{r})\rangle
      = \frac{1}{V} \int d^3 \vec{x}\,\delta(\vec{x})\delta(\vec{x}-\vec{r}) \\
      &= \int \frac{d^3 k}{(2\pi)^3} P(k)\,e^{i\vec{k}\cdot\vec{r}}.
\end{split}
    \end{equation}

$f=d\ln D/d\ln a$ is the growth rate, $b$ denotes the galaxy bias parameter accounting for uncertainties in visible galaxy formation processes, and $\mu = \cos\theta$ encodes the geometric orientation between the line-of-sight direction and the void-galaxy separation vector $\vec{r}$.

Through a Legendre polynomial expansion of the anisotropic void-galaxy correlation function  (see. Ref. \cite{Hamaus:2020cbu}), the Kaiser effect dominates in the monopole ($\ell=0$) and quadrupole ($\ell=2$) moments, which fully characterize the redshift-space distortions:

\begin{equation}
    \xi^s(\vec{s}) = \xi_0^s(s)+\frac{3\mu^2-1}{2}\xi_2^s(s),
\end{equation}

where $\xi_0^s(s)$ is the monopole term and $\xi_2^s(s)$ is the quadrupole term. These redshift-space multipoles also satisfy the identity:

\begin{equation}
    \xi_0^s(s)-\bar{\xi_0^s}(s)=\xi_2^s(s)\frac{3+f/b}{2f/b}.
\end{equation}

This relation is important for two reasons: 1) it connects redshift-space multipoles without requiring real-space computations, and 2) the multipoles depend only on $f/b$. Consequently, Kaiser-effect RSD serve as a direct tool for testing perturbation growth. Results are typically reported as $f/b$ or $f\sigma_8$.

In this work we test the growth function by means of the latter quantity.

\section{Fisher forecast for future RSD surveys}
\label{sec:fisher}

To forecast the precision with which future RSD surveys can constrain the DCDM
parameters, we use the Fisher-matrix formalism \cite{HeavensLectures}. For a set of
model parameters $\theta_j$ and an observable $\mathcal O$ measured in bins
labeled by $b$ with Gaussian uncertainties $\sigma_b$, the Fisher matrix is
\begin{equation}
F_{jk} = \sum_b \frac{1}{\sigma_b^2}
         \frac{\partial \mathcal O}{\partial \theta_j}
         \frac{\partial \mathcal O}{\partial \theta_k} ,
\label{eq:fisher}
\end{equation}
and the marginalized $1\sigma$ uncertainty on parameter $\theta_i$ is
\begin{equation}
\sigma(\theta_i) = \sqrt{\left(F^{-1}\right)_{ii}} .
\label{eq:sigma}
\end{equation}
We take $\mathcal O = f\sigma_8(z)$ as the observable, evaluated at the redshifts of
the mock catalog.

\subsection{Mock data and fiducial model}
\label{sec:mock}

We use forecast $f\sigma_8(z)$ uncertainties from mock void--galaxy catalogs designed
for the Euclid and BOSS surveys \cite{Euclid:2021xmh, Hamaus:2020cbu}, listed in
Table~\ref{tab:rsd_mock}. For the well-measured parameters we adopt the marginalised posterior means of the Planck+DESI DR2+Pantheon+ chain of Section~\ref{sec:mcmc}. For the decay sector we  parametrise $(\fdcdm\Gdcdm,\fdcdm)$ at fixed $\omcdm+\omini$, and take the $\Lambda$CDM limit $\Geff=0$ as the fiducial.

Since analytic derivatives of $f\sigma_8$ with respect to the DCDM parameters are
not available, we compute them by central finite differences, running \textsc{class} at the
fiducial and at shifted parameter values.

\begin{table}[tb]
\centering
\caption{Forecast $f\sigma_8$ uncertainties from Euclid/BOSS void mocks
\cite{Euclid:2021xmh, Hamaus:2020cbu}, used in the Fisher analysis.}
\label{tab:rsd_mock}
\footnotesize
\begin{tabular}{cc}
\toprule
$z$ & $\sigma_{f\sigma_8}$ \\
\midrule
0.38 & 0.038 \\
0.43 & 0.036 \\
0.51 & 0.031 \\
0.58 & 0.043 \\
0.61 & 0.028 \\
0.99 & 0.0060 \\
1.14 & 0.0059 \\
1.33 & 0.0064 \\
2.20 & 0.0066 \\
\bottomrule
\end{tabular}
\end{table}

\section{Results and discussion}
\label{sec:discussion}

\begin{figure}[tb]
\centering
\includegraphics[width=\columnwidth]{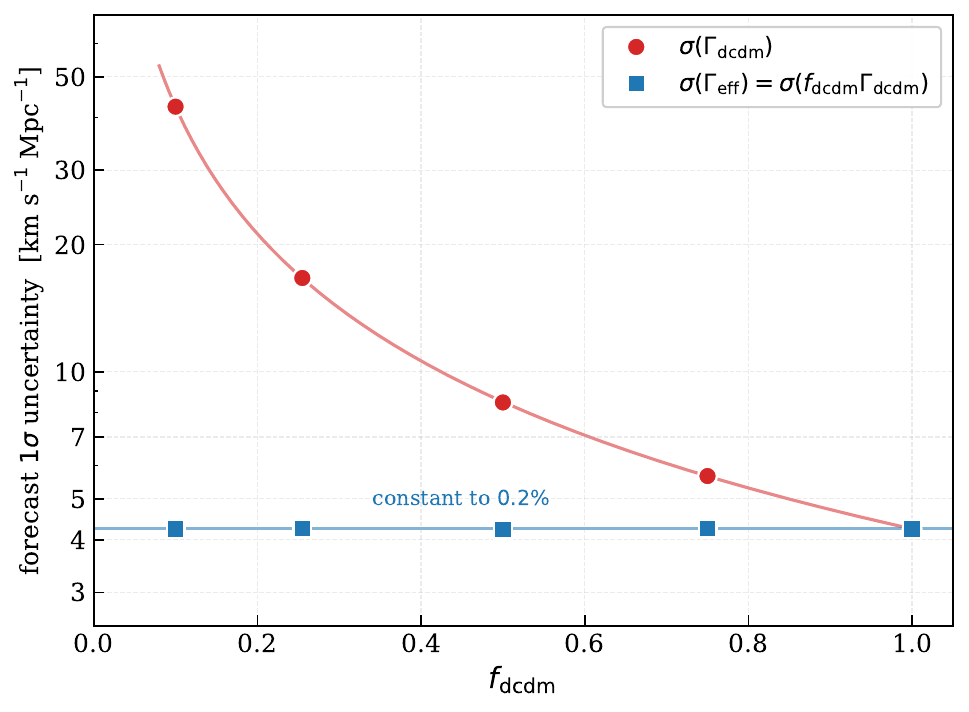}
\caption{Forecast $1\sigma$ uncertainties as a function of the unstable fraction, at the $\Lambda$CDM fiducial. The uncertainty on the effective decay rate $\Geff=\fdcdm\Gdcdm$ (blue squares) is independent of $\fdcdm$ to $0.2\%$, while the uncertainty on the decay rate alone (red circles) scales as $1/\fdcdm$. The lines show the mean value of $\sigma(\Geff)$ and the corresponding $\sigma(\Geff)/\fdcdm$.}
\label{fig:invariance}
\end{figure}

The central result of the forecast is that the uncertainty on $\Geff$ does not depend on how the decaying component is distributed. Repeating the Fisher calculation for unstable fractions between $\fdcdm=0.1$ and $\fdcdm=1$, we obtain
\begin{equation}
\sigma(\Geff) = 4.24~\kmsMpc ,
\label{eq:sigma_geff}
\end{equation}
constant across that range, whereas the uncertainty on the decay rate itself varies by an order of magnitude over the same range, $\sigma(\Gdcdm)=\sigma(\Geff)/\fdcdm$, from $4.2$ to $42~\kmsMpc$. This is shown in Figure~\ref{fig:invariance}. Growth measurements therefore constrain one combination of the two decay parameters and carry essentially no information about the orthogonal direction; a forecast quoted as an uncertainty on $\Gdcdm$ alone is only meaningful once $\fdcdm$ is specified. The results are collected in Table~\ref{tab:fisher}.

\begin{table*}[tb]
\centering
\caption{Fisher forecast from mock Euclid/BOSS $f\sigma_8$ measurements at the $\Lambda$CDM fiducial of Section~\ref{sec:mock}. The uncertainty on $\Geff$ is independent of the assumed unstable fraction; the implied uncertainty on $\Gdcdm$ is not.}
\label{tab:fisher}
\footnotesize
\begin{tabular}{lccc}
\toprule
 & $\fdcdm=0.25$ & $\fdcdm=0.50$ & $\fdcdm=1$ \\
\midrule
$\sigma(\Geff)~[\kmsMpc]$                      & $4.25$ & $4.23$ & $4.24$ \\[2pt]
$\sigma(\Gdcdm)=\sigma(\Geff)/\fdcdm~[\kmsMpc]$ & $16.7$ & $8.5$  & $4.24$ \\[2pt]
\midrule
$\taueff~[\mathrm{Gyr}]$      & $>140$ & $>141$ & $>140$ \\[2pt]
\bottomrule
\end{tabular}
\end{table*}

Taken on its own, Eq.~\eqref{eq:sigma_geff} projects to $\taueff>140$~Gyr at 95\% C.L. This is weaker than the bound already obtained in Section~\ref{sec:mcmc} from current data, $\taueff>321$~Gyr, and we stress that RSD growth measurements alone are not expected to improve on the present combined constraint.

\subsection{Comparison with previous results}
\label{sec:comparison}

\begin{figure*}[tb]
\centering
\includegraphics[width=\textwidth]{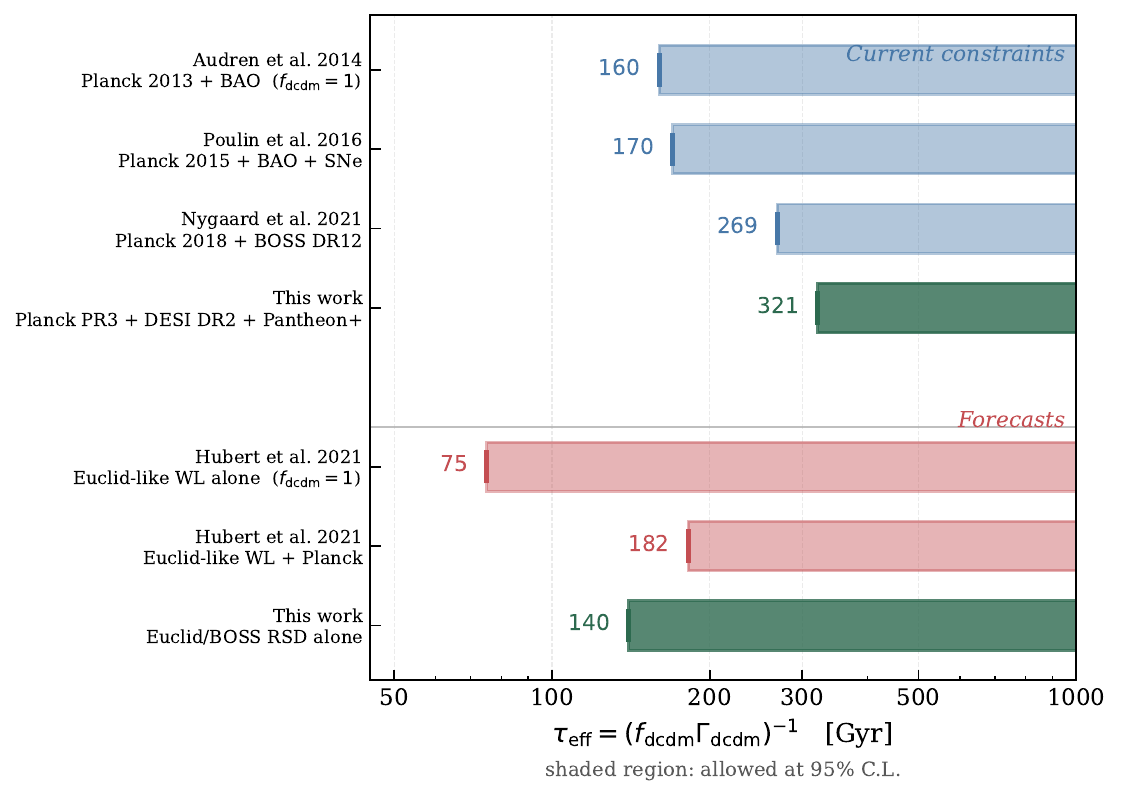}
\caption{Lower limits on the effective lifetime $\taueff=(\fdcdm\Gdcdm)^{-1}$ at $95\%$ C.L. The upper group collects constraints from current data while the lower group collects forecasts for  surveys. Shaded regions are allowed. The forecasts of Ref.~\cite{Hubert:2021khy} are quoted for $\fdcdm=1$, where $\Geff=\Gdcdm$.}
\label{fig:comparison}
\end{figure*}

Because the quantity that linear data constrain is the product $\Geff=\fdcdm\Gdcdm$, bounds from different analyses can be compared directly once they are expressed in those terms. Table~\ref{tab:comparison} collects the available determinations, and Figure~\ref{fig:comparison} shows them together with the forecasts discussed below.

The most stringent previous limit on this combination is that of Nygaard et al.~\cite{Nygaard:2020sow}, $\Geff<3.72\times10^{-3}~\mathrm{Gyr}^{-1}$ at $95\%$ C.L. from Planck 2018 together with BOSS DR12 BAO, equivalent to $\taueff>269$~Gyr. Our bound improves on it by $19\%$. The improvement is modest in absolute terms but it is obtained under weaker assumptions: Ref.~\cite{Nygaard:2020sow} fixes the neutrino sector, whereas we sample $\mnusum$ freely, and marginalising over an additional parameter that is itself only bounded from above would, other things being equal, degrade rather than tighten the limit. The gain is therefore attributable to the DESI DR2 BAO measurements, which replace BOSS DR12 in the geometric part of the dataset.

It is worth noting that Ref.~\cite{Nygaard:2020sow} reaches the same structural conclusion that we do from a different direction: in the regimes where the individual parameters are degenerate they report that $\Gdcdm$ cannot be constrained on its own and quote the product instead. The same effect has since been identified with profile likelihoods, which are free from volume effects: Holm et al.~\cite{Holm:2022eqq} find $\omini<0.0106$ at $95\%$ C.L. and $\log_{10}\Gdcdm$ entirely unconstrained at that level, and attribute the disagreement with earlier Bayesian analyses to a prior-volume effect in the $\Lambda$CDM limit $\omini\to0$. Our posteriors reproduce this behaviour, which is why we report $\Geff$ throughout.

\begin{table*}[tb]
\centering
\caption{Published $95\%$ C.L. upper limits on the effective decay rate $\Geff=\fdcdm\Gdcdm$, converted to a lower limit on $\taueff=\Geff^{-1}$. The entry of Ref.~\cite{Audren:2014bca} is quoted for $\fdcdm=1$, where $\Geff=\Gdcdm$.}
\label{tab:comparison}
\footnotesize
\begin{tabular}{llcc}
\toprule
Reference & Data & \makecell{$\Geff$\\$[10^{-3}\,\mathrm{Gyr}^{-1}]$} & \makecell{$\taueff$\\$[\mathrm{Gyr}]$} \\
\midrule
Audren et al.~\cite{Audren:2014bca}   & Planck 2013 + BAO       & $<6.25$ & $>160$ \\
Poulin et al.~\cite{Poulin_2016}      & Planck 2015 + BAO + SNe & $<5.90$ & $>170$ \\
Nygaard et al.~\cite{Nygaard:2020sow} & Planck 2018             & $<4.01$ & $>249$ \\
Nygaard et al.~\cite{Nygaard:2020sow} & Planck 2018 + BOSS DR12 & $<3.72$ & $>269$ \\
\midrule
This work & Planck PR3 + DESI DR2 + Pantheon+ & $\mathbf{<3.12}$ & $\mathbf{>321}$ \\
\bottomrule
\end{tabular}
\end{table*}

A separate question is whether the unstable fraction itself can be measured. At the $\Lambda$CDM fiducial it cannot, by construction: if nothing decays, the value of $\fdcdm$ has no effect on any observable, and the derivative $\partial f\sigma_8/\partial\fdcdm$ vanishes. Taking instead a fiducial at the currently allowed level, $\Geff=3.05~\kmsMpc$, the derivative becomes non-zero but $\Geff$ and $\fdcdm$ remain degenerate  and we find $\sigma(\fdcdm)=71$. The fraction only becomes measurable, $\sigma(\fdcdm)\simeq1.9$, for $\Geff\gtrsim20~\kmsMpc$, a regime the present data already exclude. We conclude that RSD measurements of the kind considered here constrain the lifetime of the decaying component but not its abundance, and that separating the two requires observables sensitive to the decay in a different way.

This is what makes this forecast complementary to existing ones rather than a repetition of them. Hubert et al.~\cite{Hubert:2021khy} forecast that a Euclid-like weak-lensing survey will bound the unstable fraction at $\fdcdm<0.13$--$0.49$, depending on how well baryonic feedback is calibrated, but their tightest limit on the lifetime, $\taudcdm>275$~Gyr, requires exactly that external calibration and is quoted for $\fdcdm=1$. In this work we find the opposite: redshift-space distortions bound $\Geff$ at the level of $4.24~\kmsMpc$ irrespective of $\fdcdm$, while leaving the fraction itself undetermined throughout the currently allowed range. The two observables thus constrain different directions of the same degeneracy, and a joint analysis of Euclid lensing and spectroscopic clustering would determine both parameters in a way that neither can achieve separately.

\section{Conclusions}

We have derived updated cosmological constraints on decaying cold dark matter using Planck PR3, DESI DR2 and Pantheon+, with the sum of the active neutrino masses left free, and we have forecast the sensitivity of future Euclid/BOSS redshift-space-distortion measurements to the decay parameters.

Our analysis confirms that the decay rate $\Gdcdm$ and the unstable fraction $\fdcdm$ are not separately measurable from these data. The quantity the data constrain is the effective decay rate of the total cold dark matter, $\Geff=\fdcdm\Gdcdm$, for which we obtain
\begin{equation}
\begin{gathered}
\Geff < 3.05~\kmsMpc \quad (95\%~\mathrm{C.L.}), \\
\taueff > 321~\mathrm{Gyr}.
\end{gathered}
\end{equation}
The use of this combination follows Poulin et al. \cite{Poulin_2016}. Our bound supersedes the previous best limit on this combination, $\taueff>269$~Gyr from Planck 2018 and BOSS DR12 \cite{Nygaard:2020sow}, by $19\%$, and does so while marginalising over the sum of the neutrino masses rather than fixing it. We stress that bounds of the form $\taudcdm>160$~Gyr \cite{Audren:2014bca}, derived in the fully unstable case where $\Geff=\Gdcdm$ and the degeneracy is absent by construction, should not be compared directly with a bound on $\Gdcdm$ obtained with $\fdcdm$ free, since the two refer to different quantities.

The total initial cold dark matter density is constrained at the sub-percent level, $\omcdm+\omini=0.1183\pm0.0007$, whereas the individual stable and unstable densities are anticorrelated and are not separately determined. Within the extended model we obtain $\mnusum<0.075$~eV (95\% C.L.), and we find no degeneracy between the neutrino mass and the decay rate.

The forecast uncertainty on $\Geff$ from mock Euclid/BOSS $f\sigma_8$ measurements is $4.24~\kmsMpc$, independent of the assumed unstable fraction, whereas the implied uncertainty on $\Gdcdm$ alone varies by an order of magnitude over the same range. Taken alone this projects to $\taueff>140$~Gyr, weaker than the bound from current data. We also find that the unstable fraction itself is not measurable from these data in the currently allowed range of $\Geff$: breaking the degeneracy between rate and fraction requires a probe that responds to the decay differently.

This locates the contribution of growth measurements within the wider programme of stage-IV surveys. Weak-lensing forecasts for a Euclid-like survey constrain the unstable fraction \cite{Hubert:2021khy} while redshift-space distortions, as shown here, constrain the effective decay rate of the total cold dark matter and are insensitive to how it is partitioned. Since the dominant limitation on current constraints is precisely the degeneracy between these two parameters, the natural next step is a joint analysis of the two probes, for which the forecasts presented here provide the growth-side input.

A natural extension of this analysis is to apply the same treatment to models in which the decay products are massive rather than relativistic, where the additional velocity scale breaks the exact degeneracy between rate and fraction and may allow the two to be separated. Combining RSD measurements with other complementary probes, or including larger sets of mocks, would further sharpen the test of dark matter instability.

\begin{acknowledgments}
JJJ acknowledges SECIHTI-M\'exico for the Ph.D studies scholarship program. AAAL work has been partially supported by S.N.I.I. (SECIHTI-M\'exico). JJJ and AAAL acknowledge VIEP-BUAP for supporting this work by means of the ”Proyectos VIEP 2026” program with I.D. 00844-PV/2026.
\end{acknowledgments}

\bibliographystyle{apsrev4-2}
\bibliography{biblio}

\end{document}